\documentclass[10pt]{article}
\usepackage[margin=1in]{geometry}
\usepackage{amsmath,amssymb}
\usepackage{booktabs}
\usepackage{graphicx}
\usepackage{xcolor}
\usepackage[numbers]{natbib}
\usepackage[colorlinks=true,linkcolor=blue,citecolor=blue,urlcolor=blue]{hyperref}
\usepackage{multirow}
\usepackage{algorithm}
\usepackage{algpseudocode}

\graphicspath{{figures/}}

\title{\textbf{LTX2.5-SVS: Toward Streaming Joint Singing and Video Generation}}
\author{Gaobin Yang\thanks{Email: \texttt{gaobinyang@mail.ustc.edu.cn}} \qquad Yingjie Sun \qquad Zhihao Lai\\Li Auto Inc.}
\date{}

\begin{document}
\maketitle

\begin{abstract}
We present LTX2.5-SVS, to our knowledge the first model that jointly generates singing voice and video, and does so as a streaming generator. 
Our system is built from a bidirectional 22B audio-video diffusion foundation through a three-stage pipeline: (1) singing-voice synthesis 
(SVS) capability training on the bidirectional foundation, injecting lyric, melody, and singer-timbre conditioning; (2) block-causal adaptation, which converts the bidirectional model into a dual-stream, block-causal generator 
trained by teacher forcing with closed-loop error recycling; and (3) distribution-matching distillation (DMD) with self-forcing that 
compresses the block-causal generator to few denoising steps per block while preserving singing-driven lip sync. Trained on short
($\approx$5\,s) clips, the block-causal generator produces minute-level audio-video, several times its training
horizon, in a single autoregressive rollout. We evaluate the generated singing voice and video separately. For singing performance, 
we compare objectively on the GMO-SVS test set against a series of singing-specialized models: our singing 
module approaches specialist-level singing performance. For audio-video generation, 
we compare against two released LTX-2.5 baselines on a shared internal prompt set, 
using VBench, VideoAlign, and SyncNet. Our model attains superior visual and motion quality, 
leads on imaging quality, dynamic degree, and its lip-sync confidence (LSE-C = 5.75) 
closely approaches the audio-driven baseline (5.85) while both far exceed the text-to-AV baseline (2.91). 
The text-to-AV baseline leads on text alignment (1.423 vs. 0.361) and this gap reflects our specialization in 
close-up singing portraits rather than the wider scenes the prompt describes. 
On a single A800 in bf16, the generator produces its first $\approx$1\,s chunk in 0.87\,s at $512{\times}512$ resolution,
and full end-to-end inference for a 5\,s clip takes 8.95\,s versus 151.6\,s for text-to-AV baseline  (16.9$\times$).

\medskip
\noindent\textbf{Demo page:} \url{https://liyunlongaaa.github.io/ltx2-svs-demo}
% \medskip
% \noindent\textit{Keywords:} singing voice synthesis, joint audio-video generation, block-causal diffusion, distribution matching distillation, streaming generation
\end{abstract}

\section{Introduction}

Generative modeling has been substantially advanced by diffusion transformers. Joint audio-video models such as LTX-2 \citep{ltx2} and MiniMax H3 \citep{minimaxh3}, map video and audio into continuous latent spaces and jointly model their temporal distribution. Because these models rely on bidirectional full-sequence attention, the entire timeline must be denoised simultaneously, which entails a high time-to-first-chunk (TTFC) latency and precludes interactive and streaming deployment.

In parallel, singing-voice synthesis (SVS) has matured into a distinct line of work: given lyrics and melody, and 
optionally a reference singer timbre, SVS systems synthesize the singing voice and nothing else \citep{soulxsinger,Zhang2025TCSinger2C,Zheng2025YingMusicSingerZS,Zhang2025Vevo2AU}. 
Audio-driven audio-video (AV) systems \citep{singer, Cui2024Hallo3HD, Yang2025InfiniteTalkAV, Wang2024EmotiveTalkET}  instead animate video, but only from a \emph{given} audio track, 
so the voice must already exist as input. Read together, these lines generate the voice and the video only separately: 
to our knowledge, no prior system produces the singing voice and the moving image \emph{jointly} while also streaming.

Continuous generation is itself a separate challenge, and prior work has pursued two directions. The first is cascaded pipelines, 
which generate video first and subsequently synthesize audio (or vice versa) \citep{singer, Cui2024Hallo3HD}; this severs the joint 
distribution and obstructs continuous streaming. The second turns a diffusion model into an autoregressive sampler, 
and has been pursued through two types of methods. One type enforces autoregression at the training level through a 
family of forcing strategies: CausVid \citep{causvid}, Self-Forcing \citep{selfforcing}, Self
Gradient Forcing \citep{selfgradfor}, and Causal Forcing \citep{causfor}. The other encodes the causal constraint directly 
into the model layout, training block-causal generators such as LongLive \citep{longlive} and Stable Video Infinity (SVI) \citep{svi} over 
fixed-size blocks with error recycling for long-horizon generation. This second direction, however, 
remains video-only: its recycling and distillation recipes are hard to transfer to a two-stream generator, because the 
pronounced frequency asymmetry between modalities makes a causal mask inherently sparse on the audio side. Systems that 
do target streaming joint audio-video generation with both streams \citep{omniliveavatar,omniforcing} follow a 
bidirectional-to-causal recipe that is comparatively burdensome, requiring offline Ordinary Differential Equation (ODE) synthesis and regression 
before the causal model can be trained.

\begin{figure}[t]
\centering
\includegraphics[width=\linewidth]{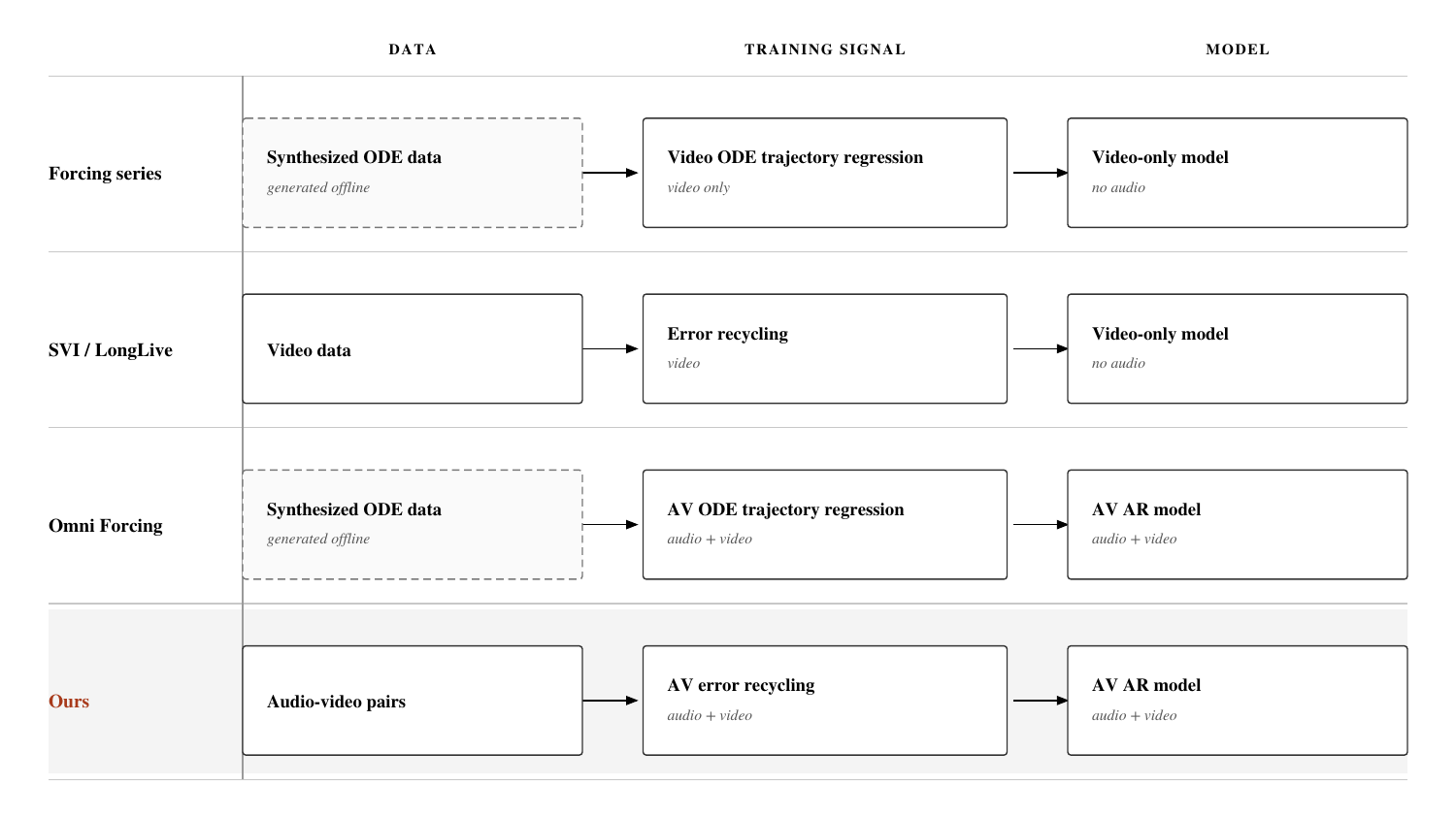}
\caption{Training paradigms for autoregressive audio-video generation. The video-only Forcing series regresses on synthesized ODE trajectories; SVI / LongLive recycle prediction errors and reuse them in training to acquire long-horizon video rollout ability; Omni Forcing applies the ODE-trajectory recipe to audio and video; our pipeline recycles prediction errors on video and audio jointly, using raw audio-video pairs directly and requiring no ODE synthesis.}
\label{fig:er-comparison}
\end{figure}

We present LTX2.5-SVS, which closes this gap starting from a bidirectional 22B joint audio-video foundation. 
We first inject lyric, melody, and singer-timbre conditions into the audio stream, then convert the model into 
causal streaming inference model with dual-stream error recycling. Distribution-matching distillation with self-forcing further 
compresses generation to a few denoising steps per block by training the student on its own rollout distribution 
rather than on generated teacher ODE trajectories, avoiding any separate causal-ODE-regression stage. 
Trained on short ($\approx$5\,s) clips, the resulting model rolls out autoregressively to minute-level audio-video 
and supports streaming inference. Figure~\ref{fig:er-comparison} contrasts these training paradigms with this work.

In summary, the main contributions of this work are:
\begin{enumerate}
\item To our knowledge, the first model that jointly generates singing voice and video, with streaming block-causal inference at few denoising steps per block.
\item We introduce dual-stream error recycling, which consists of per-modality error buffers and injection paths, to give the bidirectional joint audio-video model autoregressive capability. This is combined with teacher-forced causal training with error recycling and distribution-matching distillation with self-forcing.
\item Competitive results on both singing and audio-video generation, and a streaming generator that emits its first $\approx$1\,s chunk in 0.87\,s and finishes a 5\,s clip end-to-end in 8.95\,s versus 151.6\,s for text-to-AV baseline  (16.9$\times$), on a single A800 at $512{\times}512$ resolution.

\end{enumerate}

\section{Method}\label{sec:system}

LTX2.5-SVS is trained through three stages: singing-voice capability training on the bidirectional audio-video foundation, 
block-causal adaptation with dual-stream error recycling, and distribution-matching distillation with self-forcing to a 
few denoising steps per block. Each stage starts from the complete checkpoint exported by the previous one. 
Crucially, each stage also relies on a distinct data recipe: Stage~1 requires high-quality singing audio with lyrics, notes, 
and F0; Stage~2 requires lip-sync-supervised singing videos, which do not exist at scale and must be synthesized and 
filtered; and Stage~3 requires only on-policy rollouts and prompts, with no audio-video pairs. We therefore describe the 
data processing first, then the three training stages. An overview of the pipeline is given in Figure~\ref{fig:pipeline}.

\subsection{Singing Data Preprocessing}

Stage~1 trains the singing capability on roughly 3,000 hours of Chinese and English songs. For each song, 
a Mel-Band-RoFormer \citep{Wang2023MelBandRF} separates the vocal from the accompaniment and dereverberates it into a dry vocal track. 
Qwen3-ASR \citep{Shi2026Qwen3ASRTR} then processes the dry vocal to produce language tags, word-level timestamps, and translations, which provide the 
lyric and language conditioning. Finally, ROSVOT \citep{Li2024RobustSV} takes the dry vocal together with the Qwen3-ASR's results to estimate pitch at 
the pitch-class level and detect note boundaries, yielding the note and melody conditioning used by the SVS encoder. 

\subsection{Singing-Video Data Generation}

Due to the scarcity of high-quality singing videos, no singing-video corpus exists at the scale Stage 2 requires, 
so we synthesize one using the LTX-2.5 foundation model and filter the output for high quality. Each clip is generated 
in LTX-2.5's audio-to-video mode: a real singing vocal track serves as the conditioning signal that drives the performance, 
and the text prompt requires the shot to show a performer actively singing, with mouth and lip movements clearly visible and 
the face framed in close-up so that lip sync is readable. The timing of every mouth movement is thus determined by the audio. 
After the video is generated, each clip is scored, and only those whose VideoAlign's \citep{videoalign} visual quality (VQ) is at least 0.2 and 
whose SyncNet \citep{syncnet} lip-sync confidence (LSE-C) is at least 4.0 are retained. The prompt-side requirement and the confidence-side 
filter reinforce each other: the former asks for an acoustically driven, lip-readable performance, and the latter discards 
the clips in which that performance did not materialize, which makes the Stage 2 corpus a lip-sync-supervised dataset 
rather than a generic Audio-Visual dataset. Having obtained this relatively high-quality video data, 
we use Qwen3-Omni-30B-A3B \citep{qwen35omni2026} to view the clips and produce text descriptions, which include setting, subject appearance, shot type,
camera motion, lighting, and mood.

\subsection{Training}\label{sec:training}

\begin{figure}[t]
\centering
\includegraphics[width=\linewidth]{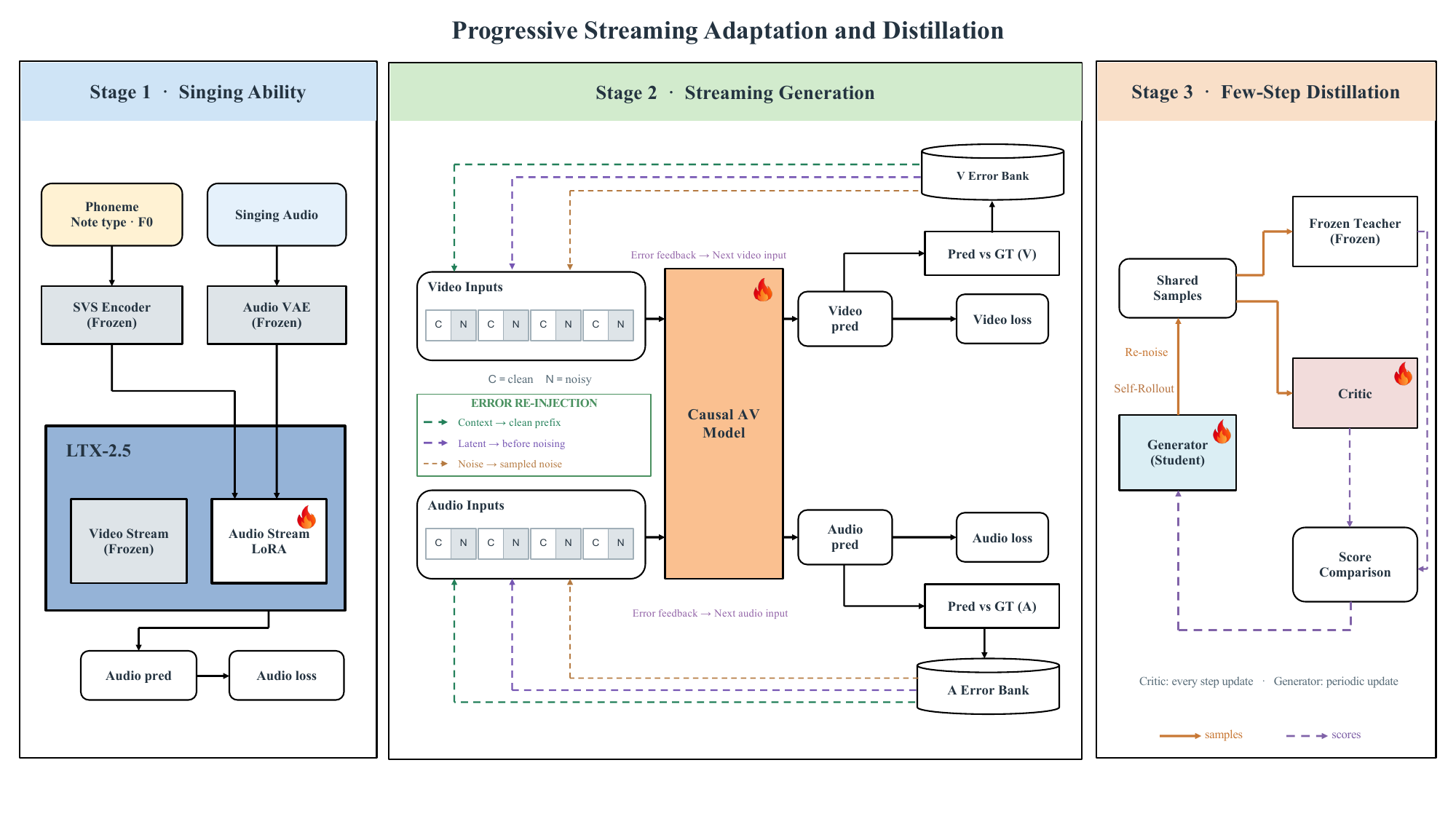}
\caption{ The overview of progressive streaming adaptation and distillation pipeline. Stage 1 instills singing ability on the bidirectional foundation; Stage 2 turns generation block-causal and streaming, with dual-stream error recycling; Stage 3 distills to few denoising steps per block.}
\label{fig:pipeline}
\end{figure}

\subsubsection{Stage 1: Singing-Capability Adaptation}\label{sec:stage1}

In this stage, as shown in the leftmost panel of Figure~\ref{fig:pipeline}, we train singing capability on the bidirectional 22B joint audio-video foundation model \citep{ltx2}. Since we lack large-scale music-video paired data, 
we use only music data for training at this stage. We train with LoRA \citep{lora}, restricting adaptation to 
the audio stream's attention and MLP blocks so that the video module's weights remain untouched.

A singer-timbre reference clip describes the target singer's vocal timbre through reference 
tokens that occupy no output timeline and are excluded from the loss. Frozen SVS encoder \citep{soulxsinger} encode lyrics, note types, and F0 into a frame-aligned embedding that is fused into the audio tokens; 
the entire condition is dropped with probability $p_{\mathrm{drop}}$ to supply the unconditional branch for classifier-free guidance (CFG).

Timesteps are sampled per \emph{sample} from a shifted logit-normal distribution. Under the flow-matching convention \citep{flowmatching}, in which the noise level $\sigma\in[0,1]$ also serves as the interpolation time, the noisy latent and velocity target are
\begin{equation}
x_\sigma = (1-\sigma)\,x_0 + \sigma\,\varepsilon, \qquad \varepsilon \sim \mathcal{N}(0, \mathbf{I}), \qquad y = \varepsilon - x_0,
\label{eq:fm}
\end{equation}
and the loss is a mask-weighted MSE computed on the audio stream:
\begin{equation}
\mathcal{L} = \frac{\sum_i m_i \, \lVert \hat{y}_{a,i} - y_{a,i} \rVert^2}{\sum_i m_i},
\label{eq:loss1}
\end{equation}
where $m_i$ excludes padding tails and reference regions.

Notably, we find that even after stage 1 post-training on audio-only data, the model retains strong video-generation capability.

\subsubsection{Stage 2: Block-Causal Streaming Adaptation}\label{sec:stage2}

The bidirectional model of Stage~1 generates a whole clip at once and therefore
cannot stream. As shown in the middle panel of Figure~\ref{fig:pipeline}, we convert it 
into a block-causal generator with a single
teacher-forcing objective and no rollout: every training step performs one
forward pass over the full clip, and the train/inference gap is closed by
replaying the model's own prediction errors into its inputs.
Algorithm~\ref{alg:s2:train} gives one complete step; below we explain the
design choices behind it.

% ---------------------------------------------------------------------
% ALGORITHM
% ---------------------------------------------------------------------
\begin{algorithm}[t]
\caption{One block-causal training step with dual-stream error recycling.}
\label{alg:s2:train}
\begin{algorithmic}[1]
\Require clean latents $x^{\mathrm v}_0,x^{\mathrm a}_0$ and their clean prefix
         (history) latents $h^{\mathrm v},h^{\mathrm a}$;
         SVS  and text conditions $c_{\mathrm{svs}},c_{\mathrm{txt}}$
\Require error banks $\{\mathcal{B}^x_m,\mathcal{B}^\varepsilon_m\}_{m\in\{\mathrm v,\mathrm a\}}$
\Require number of blocks $K$; error-scale margin $\delta$
\Require probabilities $p_c$ for each path $c\in\{\mathrm{ctx},\ell,\varepsilon\}$,
         and $p_{\mathrm{clean}}$ for training without injection
\Require block widths $(v_0,v)$ for video and $(a_0,a)$ for audio
\Statex
\Loop
\State Tail-crop the clip to $F_{\mathrm v}=v_0+v(K{-}1)$ and
       $F_{\mathrm a}=a_0+a(K{-}1)$
\State Sample an independent noise level $\sigma_k$ for each block $k$
       \Comment{shared by both streams}
\State Sample $u\sim\mathcal{U}(0,1)$ and
       $w_{\mathrm{ctx}},w_{\ell},w_{\varepsilon}\sim\mathcal{U}(0,1)$
\For{$m\in\{\mathrm v,\mathrm a\}$}
    \State Sample $\varepsilon^m\sim\mathcal{N}(0,\mathbf{I})$
    \State Initialize the three injected tensors, initially clean:
           $\tilde z^{m}_{\mathrm{ctx}}\leftarrow h^m$,
           $\tilde z^{m}_{\ell}\leftarrow x^m_0$,
           $\tilde z^{m}_{\varepsilon}\leftarrow\varepsilon^m$
    \For{$k=1,\dots,K$}
        \For{$c\in\{\mathrm{ctx},\ell,\varepsilon\}$}
            \If{$u\ge p_{\mathrm{clean}}$ \textbf{and} $w_c<p_c$}
                \State Sample a timestep bucket $\sigma'$: $k$'s own noise level if $c\neq\mathrm{ctx}$,
                       otherwise $\sigma'\leftarrow$ an independent random level
                \State Sample stored error $e$ at $(k,\sigma')$ from $\mathcal{B}^x_m$
                       if $c\in\{\mathrm{ctx},\ell\}$, else from $\mathcal{B}^\varepsilon_m$
                \State Set $\tilde z^{m}_c[\mathcal{K}_k]\leftarrow
                       \tilde z^{m}_c[\mathcal{K}_k]+\alpha e$,
                       $\alpha\sim\mathcal{U}[1-\delta,1+\delta]$
                       \Comment{additive replay, block $k$'s tokens only}
            \EndIf
        \EndFor
    \EndFor
    \State Set $x^{m}_{\sigma_k}\leftarrow(1-\sigma_k)\tilde z^{m}_{\ell}+\sigma_k\tilde z^{m}_{\varepsilon}$ and $y^{\star,m}\leftarrow\tilde z^{m}_{\varepsilon}-x^{m}_{0}$ \Comment{per-block noising}
    \State Build $\Theta^m\leftarrow[\tilde z^{m}_{\mathrm{ctx}};x^m_{\sigma_k}]$ with
           timesteps $[\mathbf 0;\sigma_k]$ and block-causal masks
\EndFor
\State $\hat y^{\mathrm v}_\theta,\hat y^{\mathrm a}_\theta\leftarrow
       f_\theta(\Theta^{\mathrm v},\Theta^{\mathrm a};\,\text{masks},
       c_{\mathrm{svs}},c_{\mathrm{txt}})$
       \Comment{one forward pass}
\State Compute the token-averaged velocity MSE with per-block weights,
       then back-propagate
\For{$m\in\{\mathrm v,\mathrm a\}$}
    \State Disable gradient computation
    \For{$k=1,\dots,K$}
        \State Set $\hat x^{m}_{0,k}\leftarrow x^{m}_{\sigma_k}-\sigma_k\,\hat y^{m}_{\theta}$ and
               $\hat\varepsilon^{\,m}_{k}\leftarrow x^{m}_{\sigma_k}+(1-\sigma_k)\,\hat y^{m}_{\theta}$
               \Comment{one-step estimates of $x^m_{0,k}$ and $\varepsilon^m_k$}
        \State Set $e^{x,m}_{k}\leftarrow\hat x^{m}_{0,k}-x^{m}_{0,k}$ and
               $e^{\varepsilon,m}_{k}\leftarrow\hat\varepsilon^{\,m}_{k}
               -\big(x^{m}_{\sigma_k}+(1-\sigma_k)\,y^{\star,m}\big)$
        \State Write $e^{x,m}_k$ and $e^{\varepsilon,m}_k$ into
               $\mathcal{B}^x_m$ and $\mathcal{B}^\varepsilon_m$, bucketed by
               block position and noise level $\sigma_k$
    \EndFor
\EndFor
\EndLoop
\end{algorithmic}
\end{algorithm}

The two streams are split into $K$ synchronized macro-blocks. Because the video
and audio VAEs emit latent frames at different rates, one standard block pairs
$v$ video with $a$ audio latent frames, i.e.\ roughly one second of content. We
write the block widths as $(v_0,v)$ for video and $(a_0,a)$ for audio, so that the total 
numbers of latent frames along the time axis are:
\begin{equation}
F_{\mathrm v}=v_0+v(K-1),\qquad F_{\mathrm a}=a_0+a(K-1),
\label{eq:s2:layout}
\end{equation}
where the extra frame in block $0$ absorbs the causal-VAE boundary offset.
Clips are tail-cropped to this grid. Below, $m\in\{\mathrm v,\mathrm a\}$
indexes the modality, $x^m_0$ and $\varepsilon^m$ are the clean latent and the
sampled noise, $h^m$ is the clean prefix (history) latent that the context
tokens are initialized from, $\hat{y}^m_\theta$ is the network velocity, and
tildes mark injected tensors.

Unlike bidirectional training, the noise level is drawn per block and broadcast
to its tokens, so each block is conditioned on a history at a different noise
level than its own, matching the configuration it meets at rollout.

\paragraph{Dual-stream error recycling.}
\label{sec:s2:recycling}
Error recycling lets the model train on the kind of dirty history it will
produce at rollout time without paying for a rollout. Each modality keeps a
latent bank and a noise bank, both indexed by (block position, timestep bucket $\sigma'$),
and three independently gated paths replay a stored error into one of the three
quantities the model consumes: the clean prefix, the clean latent, or the
sampled noise. A replay is never broadcast over the whole sequence: the error
stored for block $k$ is written only to the tokens that block $k$ occupies,
$\mathcal{K}_k$, so each block receives exactly one error per path and errors
from different blocks do not accumulate on the same token. The context path
samples across all timesteps at a fixed position, since an accumulated rollout
error may originate at any denoising step while its magnitude scales with block
position; the latent and noise paths match the block's own timestep, since they
act at the current noise level.

Because the inputs may already be corrupted, the velocity target is
\emph{self-corrected}: even for a corrupted input, the target always aims at the true underlying sample. 
The two errors written back to the banks are each a difference
between a one-step Euler estimate and its target: the latent error is defined
as $e^{x,m}_k=\hat{x}^m_{0,k}-x^m_{0,k}$, the one-step estimate of the clean
latent minus the true clean latent, and the noise error as
$e^{\varepsilon,m}_k=\hat\varepsilon^{\,m}_{k}-(x^m_{\sigma_k}+(1-\sigma_k)\,
y^{\star,m})$, the one-step estimate of the noise minus the noise
endpoint. For a complete description of the training procedure, see Algorithm~\ref{alg:s2:train}.

\subsubsection{Stage 3: Few-Step Self-Forcing Distillation}\label{sec:stage3}

Stage~2 delivers a block-causal generator, but it still requires many denoising steps per block, each costing a full forward pass, 
which is too expensive for interactive inference. We
therefore distill it to $S=4$ steps per block with distribution-matching
distillation (DMD) \citep{dmd}. Teacher, student and critic all initialize from
the \emph{same} Stage-2 causal weights: the teacher is frozen, while the student
and critic carry independent LoRA adapters. We let the student roll out its own blocks 
and have the critic score that distribution \citep{selfforcing}. Specifically, the critic is 
updated to match the score of the current generator's samples, so that it tracks the evolving 
student distribution. The generator is then updated along the teacher-minus-critic score direction, 
thereby increasing the probability assigned by the teacher relative to that assigned by the critic. 
The two updates alternate at each training step. The objective is a 
weighted sum of the two score-matching terms
\begin{equation}
\mathcal{L}_{\mathrm{DMD}} = \lambda_{\mathrm v}\,\mathcal{L}^{\mathrm v}_{\mathrm{DMD}}
                           + \lambda_{\mathrm a}\,\mathcal{L}^{\mathrm a}_{\mathrm{DMD}} .
\label{eq:dmd}
\end{equation}

\subsection{Inference}\label{sec:inference}

Generation is a block-causal rollout: each block is denoised from pure noise in
$S=4$ Euler steps, then frozen into the prefix and the next block begins.
Guidance is baked into the distilled student, since Stage~3 trains against a
guided teacher, so no classifier-free guidance pass is run at inference and each
step costs a single forward.

The prefix is cached as per-layer K/V and reused across all steps of the current
block. Two caches are maintained: the \emph{first} block's K/V are pinned for
the whole rollout as an anchor, while the remaining cache is a sliding window
that keeps only the most recent $W$ encoded blocks and evicts older ones. The
current block therefore attends to the anchor plus the last $W$ blocks, which
reduces the per-step context complexity to $O(L)$ with $L=(W+1)\,T_{\mathrm{blk}}$,
constant in the number of generated blocks. Both compute and KV memory are
therefore independent of the rollout length, apart from the output buffer.

\section{Evaluation}\label{sec:evaluation}

\subsection{Metrics}\label{sec:metrics}

\begin{itemize}
\item \textbf{Singing Performance}: We measure Word Error Rate (WER), cosine similarity (SIM) between the speaker embeddings of the synthesized audio and those of the corresponding prompt, F0 frame error (FFE), and SingMOS (a predictive singing MOS).
\item \textbf{Audio-Visual Performance}: We assess the generated video and its synchronization with the generated singing voice through three complementary instruments. VBench \citep{vbench} is 
a generation-level video benchmark covering a broad suite of dimensions; we report a subset, namely subject and background
consistency, motion smoothness, dynamic degree, and aesthetic and imaging quality. VideoAlign \citep{videoalign} rates
three dimensions: visual quality (VQ), motion quality (MQ), and text alignment (TA). 
SyncNet lip-sync \citep{syncnet} is a pretrained audio-visual synchronization network that embeds the face and audio 
streams and scores their similarity over a range of relative time offsets; we report LSE-C, 
pooled over the shared chunks, since it summarizes how confidently the mouth motion tracks the sung voice. We additionally report inference efficiency, namely TTFC, measured on a single NVIDIA A800 (Table~\ref{tab:threeway}).
\end{itemize}

\subsection{Main Results}\label{sec:results}

\subsubsection{Singing Performance}
\label{sec:singing-results}

LTX2.5-SVS's stage~1 model is evaluated on the GMO-SVS test set (802 samples: 608 Mandarin and 194 English; built from GTSinger \citep{zhang2024gtsinger}, M4Singer \citep{zhang2022m4singer}, and Opencpop \citep{wang2022opencpop}),
alongside several SVS systems, including SoulX-Singer \citep{soulxsinger}, StyleSinger \citep{stylesinger}, TCSinger \citep{Zhang2025TCSinger2C}, 
YingMusic-Singer \citep{Zheng2025YingMusicSingerZS}, and Vevosing \citep{Zhang2025Vevo2AU}, whose scores are listed in Table~\ref{tab:singing} for comparison.

\begin{table}[h]
\centering
\small
\setlength{\tabcolsep}{4pt}
\begin{tabular}{lccccccccc}
\toprule
\multirow{2}{*}{System} & \multirow{2}{*}{Training Data (hours)} & \multicolumn{4}{c}{Chinese} & \multicolumn{4}{c}{English} \\
\cmidrule(lr){3-6}\cmidrule(lr){7-10}
 &  & WER $\downarrow$ & SIM $\uparrow$ & FFE $\downarrow$ & SingMOS $\uparrow$ & WER $\downarrow$ & SIM $\uparrow$ & FFE $\downarrow$ & SingMOS $\uparrow$ \\
\midrule
GroundTruth & - & 0.074 & - & - & 4.624 & 0.197 & - & - & 4.441 \\
StyleSinger & 50 & 0.367 & 0.817 & 0.363 & 3.938 & - & - & - & - \\
TCSinger & 250 & 0.270 & 0.855 & 0.315 & 3.977 & 0.410 & 0.879 & 0.211 & 3.662 \\
YingMusic-Singer & 500 & 0.099 & \textbf{0.902} & 0.132 & 4.145 & - & - & - & - \\
Vevosing & 7k & 0.233 & 0.899 & 0.112 & 4.355 & 0.239 & \textbf{0.922} & 0.088 & \textbf{4.321} \\
SoulX-Singer & 42k & \textbf{0.065} & 0.898 & \textbf{0.046} & \textbf{4.453} & \textbf{0.174} & 0.917 & \textbf{0.037} & 4.300 \\
\textbf{Ours} & 3k & 0.120 & 0.864 & 0.092 & 4.362 & 0.283 & 0.901 & 0.073 & 4.164 \\
\bottomrule
\end{tabular}
\caption{Singing Performance on the GMO-SVS test set. Bold marks the best value per metric among the compared systems; the GroundTruth row is the reference audio and is not best-marked. Training Data column denotes the singing training duration of each system; Ours counts only the Stage~1 singing post-training hours.}
\label{tab:singing}
\end{table}

We draw three observations from Table~\ref{tab:singing}. First, SoulX-Singer remains the strongest row overall, 
posting the best WER and FFE on both splits, and the best SingMOS on the Chinese split; our singing module trails it by a modest margin and is 
second-best on pitch accuracy (FFE) in the Chinese split (0.092 vs.\ 0.046). This is the expected outcome of comparing a 
joint audio-video pipeline's singing module with purpose-built SVS systems, and it is the more informative comparison: 
the singing capability is acquired as one component of a joint generator rather than by a dedicated audio model. Second, 
pitch accuracy is the LTX2.5-SVS's relatively strongest dimension: its FFE is second-lowest among all tabulated systems on both splits, 
showing that the melodic ability is genuinely learned by the model itself. Third, the remaining margin reflects measured headroom rather than an absent 
capability; Section~\ref{sec:limitations} discusses it.

\subsubsection{Audio-Visual Performance}

Three systems are compared over the shared set described below. Ours is the complete three-stage pipeline: the Stage-1 SVS adaptation, the Stage-2 block-causal adaptation, and the Stage-3 few-step DMD student. It must generate the singing voice itself and rolls out block-causally at 4
denoising steps per block with incremental KV caching. The \textbf{audio-driven baseline} is the released LTX-2.5 audio-to-video
two-stage pipeline (\texttt{A2VidPipelineTwoStage}), which receives a given dry vocal track as its conditioning input; the
\textbf{text-to-AV baseline} is the released LTX-2.5 text-to-AV pipeline (\texttt{TI2VidOneStagePipeline}), which receives
the text prompt only and generates the two streams without any singing signal. Both baselines are generated with the released LTX-2.5 22B dev stacks \citep{ltx2} under
their default sampling configurations, including the guider parameters declared in the checkpoint metadata, so the comparison measures the effect
of our adaptations relative to that foundation. All systems are evaluated on a shared internal prompt set of singing
clips spanning 5--20\,s. Since the scoring models tend to assign higher scores to longer videos, generations longer
than 5 s are cut into fixed 5 s chunks. Every chunk is then scored by the VideoAlign model, SyncNet, and VBench. We report per-system chunk-pooled means over this shared set,
computed directly from the raw per-chunk scores. Inference efficiency
is additionally benchmarked on 5-second songs at the default $512{\times}512$ resolution
output resolution on a single A800, reporting generator-only time-to-first-chunk (TTFC$_{\mathrm{gen}}$), end-to-end first-chunk latency (TTFC), and end-to-end runtime.

\begin{table}[h]
\centering
\scriptsize
\setlength{\tabcolsep}{0.5pt}
\resizebox{\textwidth}{!}{%
\begin{tabular}{lcccccccccccccc}
\toprule
\multirow{2}{*}{\raisebox{-2.5pt}{System}} & \multicolumn{6}{c}{\raisebox{0.55\normalbaselineskip}{VBench}} & \multicolumn{4}{c}{\raisebox{0.55\normalbaselineskip}{VideoAlign}} & \multicolumn{1}{c}{\raisebox{0.55\normalbaselineskip}{SyncNet}} & \multicolumn{3}{c}{\raisebox{0.55\normalbaselineskip}{Inference efficiency}} \\
\cmidrule(lr){2-7}\cmidrule(lr){8-11}\cmidrule(lr){12-12}\cmidrule(lr){13-15}
 & \shortstack{Subject\\consistency $\uparrow$} & \shortstack{Background\\consistency $\uparrow$} & \shortstack{Motion\\smoothness $\uparrow$} & \shortstack{Dynamic\\degree $\uparrow$} & \shortstack{Aesthetic\\quality $\uparrow$} & \shortstack{Imaging\\quality $\uparrow$} & \raisebox{0.55\normalbaselineskip}{VQ $\uparrow$} & \raisebox{0.55\normalbaselineskip}{MQ $\uparrow$} & \raisebox{0.55\normalbaselineskip}{TA $\uparrow$} & \raisebox{0.55\normalbaselineskip}{Overall $\uparrow$} & \raisebox{0.55\normalbaselineskip}{LSE-C $\uparrow$} & \raisebox{0.55\normalbaselineskip}{TTFC$_{\mathrm{gen}}$ $\downarrow$} & \raisebox{0.55\normalbaselineskip}{TTFC $\downarrow$} & \raisebox{0.55\normalbaselineskip}{Runtime $\downarrow$} \\
\midrule
audio-driven baseline & 0.927 & 0.942 & 0.993 & 0.690 & \textbf{0.592} & 61.54 & $-0.375$ & $-0.256$ & 1.247 & 0.616 & \textbf{5.85} & \multicolumn{1}{c}{-} & \multicolumn{1}{c}{-} & \multicolumn{1}{c}{-} \\
text-to-AV baseline & \textbf{0.957} & \textbf{0.956} & \textbf{0.994} & 0.644 & 0.586 & 65.55 & $0.027$ & $-0.127$ & \textbf{1.423} & \textbf{1.323} & 2.91 & 110.1\,s & 151.6\,s & 151.6\,s \\
\textbf{Ours} & 0.898 & 0.923 & 0.993 & \textbf{0.900} & 0.545 & \textbf{65.65} & \textbf{0.235} & \textbf{0.047} & 0.361 & 0.643 & 5.75 & $\mathbf{0.87}$\,s & $\mathbf{2.16}$\,s & $\mathbf{8.95}$\,s \\
\bottomrule
\end{tabular}}%
\caption{Main results on VBench, VideoAlign, and SyncNet. Best results are in bold.}
\label{tab:threeway}
\end{table}

We draw four observations from Table~\ref{tab:threeway}. First, our system leads on
VideoAlign's VQ (0.235 vs.\ 0.027 and $-0.375$) and MQ (0.047 vs.\ $-0.127$ and
$-0.256$), and on VBench's dynamic degree and imaging quality; motion smoothness is
essentially tied (0.993--0.994). Second, these VQ/MQ margins partly reflect our
close-up-portrait training distribution, which VideoAlign scoring favors, so they should
not be read as superiority on other scenes. Third, our lower text alignment (0.361 vs.\
1.247 and 1.423) follows directly from this same distribution: trained on close-up
singing faces, the model attends to the face and mouth that drive lip sync and
under-attends to the prompt's scene description, whereas the general-scene baselines
follow it more faithfully; since TA dominates the aggregate VideoAlign score, this
training-domain effect—not a deficit in visual or motion quality—places the text-to-AV
baseline ahead on Overall. Fourth, we trail on subject/background consistency and
aesthetic quality, and our lip-sync confidence (5.75) approaches but does not exceed the
audio-driven baseline (5.85), while both far exceed the text-to-AV baseline (2.91).
Section~\ref{sec:limitations} treats text alignment and limited scene coverage as open
problems.

In fact, videos generated by streaming models are usually less stable than those from bidirectional models. The advantage of streaming generation 
instead lies in latency and throughput. 
We report latency at two granularities, all measured in bf16. Generator-only first-chunk latency  is 0.87\,s:
the first $\approx$1\,s block is fully denoised in 0.87\,s.
End-to-end first-chunk latency is 2.16\,s, measured from when the prompt string enters the text encoder to when 
the first chunk is decoded to pixels and waveform; of this, 1.09\,s is first-chunk VAE decoding.
Because text-to-AV baseline  has no streaming output, both of its corresponding numbers equal its full-clip cost: 110.1\,s
for denoising and 151.6\,s end-to-end.  The 70$\times$ ratio
(151.6\,s / 2.16\,s) therefore measures the architectural ability to emit a chunk early,
whereas the 16.9$\times$ ratio (151.6\,s / 8.95\,s) measures the speed difference in
producing the full video. The generator-only number is
meaningful: in some deployment scenarios the text prompt is fixed and its encoding can therefore 
be cached, and VAE decoding can be parallelized across multiple GPUs; under these conditions only 
the generator latency reflects the streaming capability of the architecture itself.

\section{Conclusion}\label{sec:conclusion}

LTX2.5-SVS demonstrates that a bidirectional joint audio-video foundation can be turned into a singing-video 
generator while achieving competitive results in both singing and video generation. The pipeline consists of three stages, 
each addressing one problem: singing-capability learning on the bidirectional model, causal adaptation through 
dual-stream error recycling, and distribution-matching distillation to few steps with self-forcing. 

\subsection{Future work}\label{sec:limitations}

Three limitations define the work ahead, each with the direction we intend to pursue.

\paragraph{Long-horizon stability.} Although we trained only on 5 s of audio-video data in Stage~2, the model is able to generate fairly stable minute-long videos. However, we observe that as generation length grows, the background and objects in the video still become unstable, and the audio becomes unstable as well; even when the result sounds continuous and plausible, the sung voice can drift from the input lyrics. The work ahead is to mitigate this drift, including the error accumulation of the bounded-window cache and mechanisms that keep the sung content aligned with the input lyrics.

\paragraph{Data scale and prompt robustness.} The training data covers too few scenes and styles, so the model relies heavily on the text prompt: prompts close to the training distribution reliably yield higher-quality video, while out-of-distribution prompts degrade. Part of the text-alignment regression reported in Section~\ref{sec:results} is attributable to this dependence rather than to the distillation itself. Broadening scene and style coverage so that quality depends less on the prompt falling near the training distribution should recover part of that regression.

\paragraph{Singing-quality limitations.} Despite the strengths reported in Section~\ref{sec:singing-results}, a gap to the dedicated SVS specialist remains on the singing metrics. In addition, owing to resource constraints, our few-step distilled model did not focus on the timbre-specification capability of Stage 1 during development. We will therefore continue to improve the quantity and quality of the singing training data and refine this in future work.

\bibliographystyle{unsrtnat}
\bibliography{references}

\end{document}